\documentclass[
    reprint, aps, prl, superscriptaddress,
    amsmath, amssymb
]{revtex4-2}

\usepackage[T1]{fontenc}
\usepackage{graphicx}
\usepackage[table]{xcolor}
\usepackage{bm}
\usepackage{siunitx}
\usepackage{mathtools}
\usepackage{booktabs}
\usepackage{makecell}
\usepackage{braket}
\usepackage{bbm}
\usepackage[normalem]{ulem}
\usepackage[colorlinks=true, allcolors=blue]{hyperref}
\usepackage{cancel}
\usepackage{xspace}
\usepackage{tikz}

\DeclareRobustCommand*\circled[1]{%
  \tikz[baseline={([yshift=-.5ex]char.center)}]{%
    \node[shape=circle, draw, inner sep=0pt,
          minimum size=1.15em, font=\tiny] (char) {#1};}}

\setcitestyle{notesep={ }}

\DeclareSIUnit\Gauss{G}
\DeclareSIUnit\rad{rad}
\DeclareSIUnit\mrad{mrad}
\DeclareSIUnit\Er{\text{$\mathrm{E}^{\mathrm{R}}$}}
\DeclareSIUnit\Eri{\text{$\mathrm{E}_{\ensuremath{i}}^{\mathrm{R}}$}}
\DeclareSIUnit\Erx{\text{$\mathrm{E}_{\ensuremath{x}}^{\mathrm{R}}$}}
\DeclareSIUnit\Ery{\text{$\mathrm{E}_{\ensuremath{y}}^{\mathrm{R}}$}}
\DeclareSIUnit\Erxl{\text{$\mathrm{E}_{\ensuremath{x},\mathrm{L}}^{\mathrm{R}}$}}
\DeclareSIUnit\Eryl{\text{$\mathrm{E}_{\ensuremath{y},\mathrm{L}}^{\mathrm{R}}$}}
\DeclareSIUnit\Erz{\text{$\mathrm{E}_{\ensuremath{z}}^{\mathrm{R}}$}}
\DeclareSIUnit\as{\text{$a_\mathrm{s}$}}
\DeclareSIUnit\ab{\text{$a_\mathrm{B}$}}

\newcommand{\beq}{\begin{equation}}
\newcommand{\eeq}{\end{equation}}

\newcommand{\abs}[1]{\lvert #1 \rvert}

\newcommand{\id}{\mathbbm{1}}

\NewCommandCopy{\IBCSI}{\SI}
\NewCommandCopy{\IBCcite}{\cite}

\newcommand{\citesm}[1]{\cite{sm}}

\newcommand{\hH}{\hat{H}}

\def\dpp{\boldsymbol{\wp}}

\makeatletter
\def\maketitle{
\@author@finish
\title@column\titleblock@produce
\suppressfloats[t]}
\makeatother

\begin{document}

\setcounter{secnumdepth}{0}

\newcommand{\partitle}[1]{\subsection*{#1}}

\newcommand{\papertitle}{Coherent out-of-light-cone excitations in a subwavelength atom array}

\title{\papertitle{}}

\author{Daniel Adler}
    \affiliation{Max-Planck-Institut f\"ur Quantenoptik, Hans-Kopfermann-Stra\ss e 1, 85748 Garching, Germany}
    \affiliation{Munich Center for Quantum Science and Technology (MCQST), 80799 Munich, Germany}
\author{David Gröters}
    \affiliation{Max-Planck-Institut f\"ur Quantenoptik, Hans-Kopfermann-Stra\ss e 1, 85748 Garching, Germany}
    \affiliation{Munich Center for Quantum Science and Technology (MCQST), 80799 Munich, Germany}
    \affiliation{Fakult\"at f\"ur Physik, Ludwig-Maximilians-Universit\"at, Schellingstra\ss e 4, 80799 M\"unchen, Germany}
\author{Suchita Agrawal}
    \affiliation{Max-Planck-Institut f\"ur Quantenoptik, Hans-Kopfermann-Stra\ss e 1, 85748 Garching, Germany}
    \affiliation{Munich Center for Quantum Science and Technology (MCQST), 80799 Munich, Germany}
\author{Guillaume Brochier}
    \affiliation{Max-Planck-Institut f\"ur Quantenoptik, Hans-Kopfermann-Stra\ss e 1, 85748 Garching, Germany}
    \affiliation{Munich Center for Quantum Science and Technology (MCQST), 80799 Munich, Germany}
\author{Cosimo~C.~Rusconi}
    \affiliation{Max-Planck-Institut f\"ur Quantenoptik, Hans-Kopfermann-Stra\ss e 1, 85748 Garching, Germany}
    \affiliation{Instituto de F\'isica Fundamental - Consejo Superior de Investigaciones Cient\'ifica (CSIC), Madrid, Espa\~na.}
    \affiliation{Department of Physics, Columbia University, New York, New York 10027, USA.}
\author{J. Ignacio Cirac}
    \affiliation{Max-Planck-Institut f\"ur Quantenoptik, Hans-Kopfermann-Stra\ss e 1, 85748 Garching, Germany}
    \affiliation{Munich Center for Quantum Science and Technology (MCQST), 80799 Munich, Germany}
\author{Johannes Zeiher}
    \affiliation{Fakult\"at f\"ur Physik, Ludwig-Maximilians-Universit\"at, Schellingstra\ss e 4, 80799 M\"unchen, Germany}
    \affiliation{Max-Planck-Institut f\"ur Quantenoptik, Hans-Kopfermann-Stra\ss e 1, 85748 Garching, Germany}
    \affiliation{Munich Center for Quantum Science and Technology (MCQST), 80799 Munich, Germany}
\author{Immanuel Bloch}
    \affiliation{Max-Planck-Institut f\"ur Quantenoptik, Hans-Kopfermann-Stra\ss e 1, 85748 Garching, Germany}
    \affiliation{Munich Center for Quantum Science and Technology (MCQST), 80799 Munich, Germany}
    \affiliation{Fakult\"at f\"ur Physik, Ludwig-Maximilians-Universit\"at, Schellingstra\ss e 4, 80799 M\"unchen, Germany}
\author{Pascal Weckesser}
    \email{pascal.weckesser@mpq.mpg.de}
    \thanks{Corresponding author.}
    \affiliation{Max-Planck-Institut f\"ur Quantenoptik, Hans-Kopfermann-Stra\ss e 1, 85748 Garching, Germany}
    \affiliation{Munich Center for Quantum Science and Technology (MCQST), 80799 Munich, Germany}

\date{\today}

\begin{abstract}
	The spontaneous emission of an isolated atom is fixed by its coupling to vacuum, but nearby atoms can modify it collectively through interference.
Ordered two-dimensional arrays with subwavelength spacing make these cooperative effects controllable, as their collective eigenmodes are spin waves that radiate only into photons with phase-matched in-plane momentum.
Spin waves with a spatial period shorter than the optical wavelength, so-called out-of-light-cone excitations, match no free-space photon and therefore cannot radiate.
While this makes them promising for storing light, it also renders them fundamentally inaccessible, since by time reversal no single photon can excite them.
Here we overcome this restriction using a three-photon transition whose combined in-plane momentum exceeds that of any free-space photon, and coherently excite a selected out-of-light-cone spin wave in a two-dimensional Mott insulator of $^{87}$Rb atoms.
We observe strong subradiance both spectrally and temporally, with a sixteenfold improved lifetime compared to an isolated atom.
Interference of two successive excitations shows that the spin wave retains its imprinted phase far beyond the coherence limit of a single atom.
We identify vacancies, atomic motion and the simultaneous excitation of several collective modes as the main limitations to lifetime and phase coherence.
Our results establish coherent control over non-radiative states in atom arrays, opening free-space routes to subradiant photon storage, directional single-photon emission and nonlinear quantum optics.
\end{abstract}

\maketitle


\section{Introduction}


\begin{figure*}[t!]
    \centering
    \includegraphics{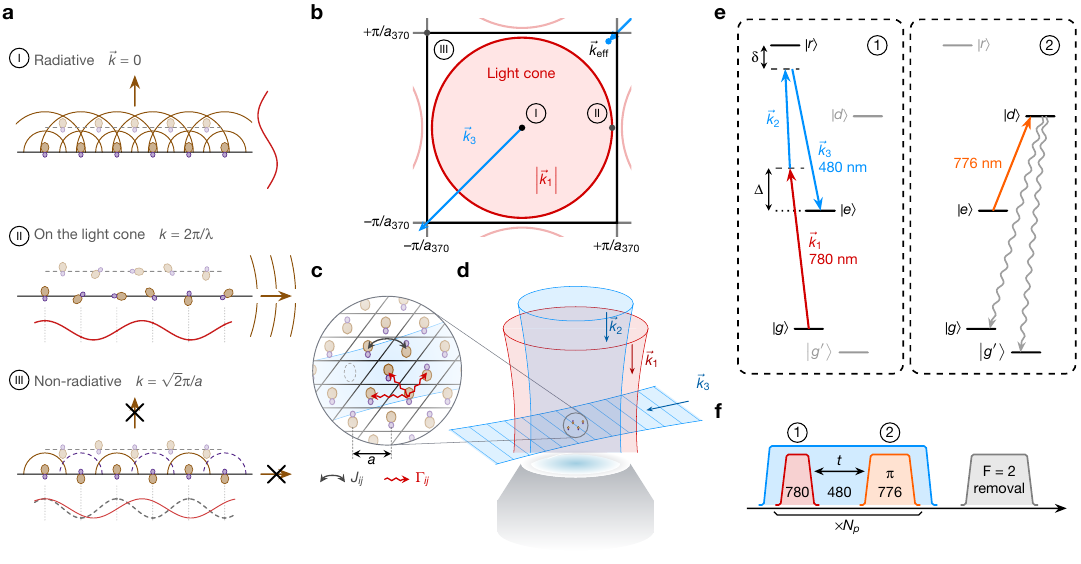}
    \caption{
    \textbf{Out-of-light-cone excitations in subwavelength arrays, excitation and detection scheme.}
    \textbf{a} Excitations inside and outside the light cone in atomic arrays. Where ``phase-matching'' is possible, the collective modes of the atomic dipoles (purple-brown ovals) can interfere constructively and radiate (\circled{I} and \circled{II}). For lattice spacings shorter than $\lambda / \sqrt{2}$ (in 2D) some quasimomenta cannot be excited directly; they are strongly subradiant and do not radiate due to destructive interference, \circled{III}.
    \textbf{b} Brillouin zone with light cone. The 2D Brillouin zone divides into two regions: modes inside the light cone (red circle) and modes outside it. Since the two out-of-plane beams imprint no in-plane momentum, the three-photon drive addresses a mode outside the light cone determined by the in-plane wavevector $\vec{k}_3$, which extends beyond the Brillouin zone and folds back to $\vec{k}_\text{eff}$ near the corner.
    \textbf{c} Lattice geometry and light-matter interactions. Atoms are placed in a 2D magic square lattice with $a_{370} / \lambda \approx 0.47$ such that nearby atoms experience strong dipole-dipole interactions $J_{ij}$ and $\Gamma_{ij}$.
    \textbf{d} Beam geometry relative to the atomic plane and the quantum gas microscope. We use a three-photon transition with one in-plane beam (blue) and two out-of-plane beams (red, blue) that imprint no in-plane quasimomentum.
    \textbf{e} Electronic level scheme. From the ground state $\ket{g}$, we drive a three-photon transition via the Rydberg state $\ket{r}$ to the excited state $\ket{e}$ (step \circled{1}). To detect the excited state population on the D2 $\ket{g} \leftrightarrow \ket{e}$ cycling transition, we optically pump the atoms to $\ket{d}$ (step \circled{2}), from which they can decay to other hyperfine ground states that are not removed by a resonant $\ket{g}$ push-out pulse.
    \textbf{f} Pulse scheme for the three-photon excitation and detection. Following the excitation pulse, we probe the excited state population after a variable wait time. We repeat this pulse sequence multiple times to increase the signal-to-noise ratio before removing the ground state atoms.
    }
    \label{fig:1}
\end{figure*}

Tailoring how atoms emit light is a central theme in quantum optics.
Shaping the surrounding vacuum modes with mirrors and resonators enhances or inhibits the emission~\cite{Purcell1946, Kleppner1981, Hulet1985}, the basis of cavity quantum electrodynamics~\cite{Reiserer2015}.
In free space, the emission can alternatively be tuned by interference.
When atoms are placed close to one another, the fields they emit interfere, giving rise to collective super- and subradiance, in which the ensemble decays faster or slower than a single atom~\cite{Weisskopf1930, Dicke1954, Gross1982}.
Subradiant states are particularly intriguing, as they shield an optical excitation and its phase from radiative decay.
In disordered atomic clouds, where subradiance has been observed~\cite{Guerin2016, Ferioli2021}, an absorbed photon creates a single excitation shared by all atoms, a so-called spin wave, which carries the phase pattern of the incoming photon~\cite{Scully2006}.
Because the atoms sit at random positions, however, this spin wave is not a collective eigenmode but a superposition of many modes.
Subradiance can therefore arise only by chance, as a slowly decaying long-time tail for a small fraction of the atoms.
A coherent drive, moreover, addresses subradiant modes only weakly and unselectively.
Even with control over the phase of the spin wave, shifting it away from phase matching only suppresses superradiance~\cite{He2020,he2020atomic}, while the decay remains bounded from below by the single-atom rate $\Gamma_0$~\cite{he2020atomic,Scully2015}.
%
%

%
%
%
%
%

%
Arranging the atoms in an ordered array with a lattice spacing $a$ below the emitted wavelength $\lambda$, in contrast, turns this collective decay from an uncontrolled into a controllable property of the system, which can be engineered through the geometry of the array~\cite{Porras2008,Bettles2016, Shahmoon2017, Asenjo-garcia2017}.
%
%
In a two-dimensional ordered array, the translational symmetry within the plane makes the spin waves themselves the collective eigenmodes.
Each is labeled by its in-plane quasimomentum $\vec q$ and decays at its own rate $\Gamma_{\vec q}$.
Which spin wave a photon excites is determined by its angle of incidence $\theta$, which imprints an in-plane momentum $\abs{\vec q} = k_0 \sin\theta$ onto the array, with $k_0 = 2\pi/\lambda$ denoting the free-space wavenumber (Fig.~\ref{fig:1}a).
For in-plane driving ($\sin\theta = 1$), the quasimomentum reaches its maximal value, defining the light cone $|\vec q| \le k_0$.
For a spin wave inside the light cone, the subwavelength spacing suppresses higher diffraction orders, so that it re-radiates only into the phase-matched reflected and transmitted directions, turning the array into a near-perfect mirror~\cite{Bettles2016, Shahmoon2017}.
For a two-dimensional square array with $a < \lambda/\sqrt{2}$, the first Brillouin zone extends beyond the light cone, so that the array also supports spin waves with $\abs{\vec q} > k_0$ (Fig.~\ref{fig:1}b).
These out-of-light-cone states have a spatial period shorter than the optical wavelength, such that the field emitted by the array cancels in every direction.
Consequently, in an ideal infinite array, these states do not decay at all~\cite{Porras2008,Asenjo-garcia2017}, and even in finite arrays with residual motion and defects their lifetime extends far beyond $1/\Gamma_0$~\cite{Volkov2024, Nielsen2026}.
Such non-radiative states have therefore been proposed for efficient photon storage in quantum memories~\cite{Facchinetti2016, Asenjo-garcia2017,Manzoni2018}.
Shifting the quasimomentum back inside the light cone would release the stored excitation on demand, with the emission direction set by the new quasimomentum~\cite{Facchinetti2016, Ballantine2020}.
These long-lived spin waves could further enable protected transport of excitations~\cite{Needham2019, Ballantine2020}, quantum nonlinear optics~\cite{Rusconi2021} and waveguide-like coupling between emitters placed near the array~\cite{Masson2020, Patti2021}.
Coherently exciting these out-of-light-cone modes, however, is hindered by the same property that protects them. By time-reversal symmetry, a mode that cannot emit into free space cannot be excited by any single free-space photon either~\cite{Gross1982, Asenjo-garcia2017}.%
Experiments on two-dimensional arrays have therefore focused on spin waves inside the light cone.
In the linear-response regime, an array driven at normal incidence ($\vec{q}=0$) has been shown to act as a cooperative mirror, with enhanced reflectance and a subradiant resonance narrower than the natural linewidth~\cite{Rui2020}.
Through Rydberg interactions, the reflection of such a mirror has been coherently switched by a single control atom~\cite{Srakaew2023,bekenstein2020}.
Beyond linear response, strong subradiance has recently been observed after almost full inversion of an array~\cite{Douglas2026}. There, the incoherent decay populates many collective modes at once, including long-lived ones~\cite{Rubies2023}.
The coherent preparation of a selected spin wave outside the light cone, however, has not yet been achieved.
Proposed routes include controlled field gradients~\cite{Plankensteiner2015}, spatially engineered Zeeman shifts~\cite{Facchinetti2016}, heralded free electrons~\cite{Shen2026} and multi-photon transitions, whose combined in-plane momentum can lie beyond the light cone~\cite{Porras2008,Rusconi2021, Cech2023}.
In this work, we coherently excite a selected spin wave outside the light cone in a two-dimensional Mott insulator of $^{87}$Rb atoms using a three-photon transition.
The addressed modes are strongly subradiant, with a lifetime enhanced by a factor of $\tau/\tau_0=16.1(2.0)$ over the single-atom natural lifetime.
Applying the same drive in a reference lattice of larger spacing, where the three-photon excitation lies inside the light cone, yields no comparable enhancement. The long lifetime thus arises from the position of the spin wave outside the light cone.
A Ramsey-like sequence between two phase-controlled excitation pulses shows that the excitation keeps its imprinted phase for 15.6(2.2)\,$\tau_0$, beyond the optical coherence limit of $2\,\tau_0$ for an isolated atom.
Spectroscopy reveals a line narrowed well below the natural linewidth $\Gamma_0$, with a collective Lamb shift consistent with the array's dispersion relation.
Finally, controlled dilution identifies vacancies as the main remaining limit on the lifetime, alongside residual motion normal to the array plane.
Together, these results establish the coherent addressing of long-lived spin waves outside the light cone.


\begin{figure*}[t!]
    \centering
    \includegraphics{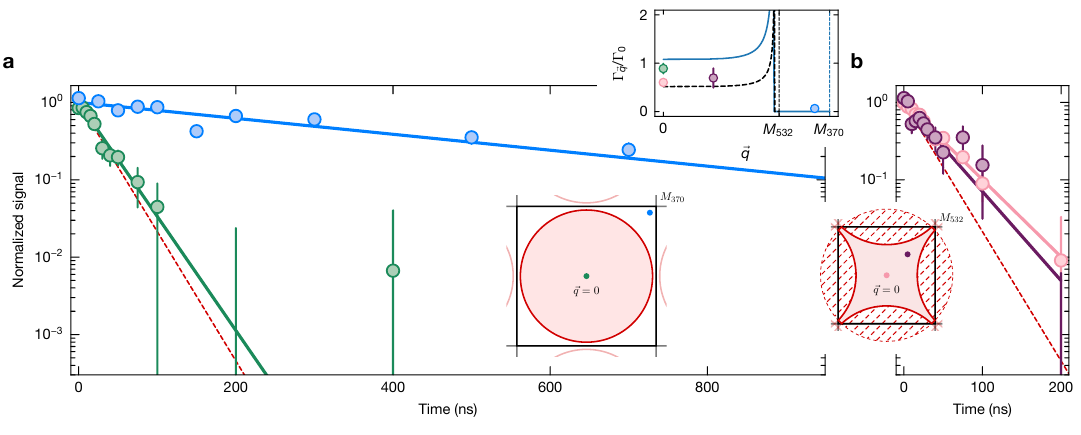}
    \caption{
    \textbf{Lifetimes for single- and three-photon excitation in different lattices.}
    \textbf{a} Lifetimes for single-photon (green) and three-photon (blue) excitation in the magic lattice with spacing $a_{\mathrm{370}}$. In the three-photon case, we observe a strong enhancement over the natural lifetime (red dashed line), consistent with the excitation of long-lived modes outside the light cone. The upper inset shows the theoretically expected decay rates for an infinite system with unity filling within the first Brillouin zone, indicated as the blue (dashed black) line for lattice spacing $a_{\mathrm{370}}$ ($a_{\mathrm{532}}$), and the measured decay rates at the quasimomenta we couple to. The lower inset shows the Brillouin zone with the light cone and the two quasimomenta we couple to.
    \textbf{b} Lifetimes for single-photon (pink) and three-photon (purple) excitation in the larger-spacing lattice with spacing $a_{\mathrm{532}}$. Both excitations lie inside the light cone and are weakly subradiant, as expected at this spacing and imprinted quasimomentum. The inset shows the first Brillouin zone with the light cone being folded back via reciprocal lattice vectors. Data rescaled in magnitude for presentation. All error bars denote the standard error of the mean (s.e.m.).
    }
    \label{fig:2}
\end{figure*}

\section{Experimental system}

We prepare a two-dimensional Mott insulator of around 500 $^{87}$Rb atoms in a single plane of a vertical optical lattice, at a filling of around $\SI{90}{\percent}$ in the analyzed region~\citesm{}.
The atoms are prepared in the state $\ket{g} = \ket{5\mathrm{S}_{1/2}, F=2, m_F=-2}$, where $F$ is the total angular momentum quantum number and $m_F$ its projection onto the vertical quantization axis, set by a magnetic offset field of $\SI{3.3}{G}$.
The in-plane confinement is provided by a square optical lattice of spacing $a_{370} = \SI{370}{\nano\metre}$, generated using laser light at $\lambda_\text{lat} = \SI{740}{\nano\metre}$.
This wavelength realizes magic trapping conditions, providing identical dynamical polarizabilities, and hence identical trapping potentials, for both states $\ket{g}$ and $\ket{e}= \ket{5\mathrm{P}_{3/2}, F=3, m_F=-3}$ of the D2 cycling transition at $\lambda = \SI{780}{\nano\metre}$~\cite{sm, Arora2007}.
The magic lattice thereby avoids the heating caused by antitrapping of the excited state, which limited previous experiments~\cite{Rui2020}.
The vertical lattice, by contrast, remains at $\SI{1064}{\nano\metre}$ for technical reasons.
Beyond magic trapping, the short spacing $a_{370}<\lambda/\sqrt2$ places many states outside the light cone, where no single photon can reach them at any angle of incidence (Fig.~\ref{fig:1}b).
To overcome this fundamental single-photon constraint, we employ a three-photon scheme (Fig.~\ref{fig:1}d-e) to couple to such states.
The three photons connect $\ket{g}$ to $\ket{e}$ through two intermediate states (Fig.~\ref{fig:1}e).
The $\SI{780}{\nano\metre}$ photon is detuned by $\Delta$ from $\ket{e}$ itself, the first $\SI{480}{\nano\metre}$ photon by $\delta$ from a Rydberg state $\ket{r} = \ket{33\mathrm{S}_{1/2}}$, and the second $\SI{480}{\nano\metre}$ photon brings the atom back down to $\ket{e}$.
Both detunings keep the intermediate states essentially unpopulated.
Two beams, at \SI{780}{\nano\meter} and \SI{480}{\nano\meter}, propagate normal to the atomic array, such that their in-plane wavevectors vanish ($\vec{k}_\parallel = 0$).
The third beam, also at \SI{480}{\nano\meter}, is in-plane at $\SI{45}{\degree}$ to the lattice axes.
Its wavevector lies beyond the first Brillouin zone and folds back to a quasimomentum $|\vec q| = 1.36\,k_0$ near the zone corner, outside the light cone (Fig.~\ref{fig:1}b).
With a single excitation in the array, the drive therefore prepares the spin wave $\ket{\psi}_{\vec q} = N^{-1/2}\sum_j e^{\mathrm{i} \vec q \cdot \vec r_j}\ket{e_j}$, a phase pattern shared by all $N$ atoms, with $\ket{e_j}$ the state in which only the atom at $\vec r_j$ is excited.
We reveal the cooperative nature of the out-of-light-cone excitations through their suppressed radiative decay.
For an isolated atom, the $\ket{g} \leftrightarrow \ket{e}$ transition has a natural linewidth $\Gamma_0 / 2\pi = \SI{6.07}{\mega\hertz}$~\cite{Steck2025}, corresponding to a natural lifetime of $\tau_0 = \SI{26.2}{\nano\second}$.
We probe the modification of this decay within the array by directly measuring the population in the $\ket{e}$ state as a function of time.
To this end, an optical pumping laser at $\SI{776}{\nano\metre}$ couples $\ket{e}$ to $\ket{d} = \ket{5\mathrm{D}_{3/2}}$ (Fig.~\ref{fig:1}e), from which a fraction of the population decays to $\ket{g'} = \ket{5\mathrm{S}_{1/2}, F=1}$~\cite{sm}.
To detect $F=1$ atoms, whose number is directly proportional to the $\ket{e}$ population, we first remove the $F=2$ atoms with a push-out beam.

To resolve this time dependence on the nanosecond scale, we employ a field-programmable gate array (FPGA) to generate pulses and arbitrary waveforms with sub-nanosecond resolution.
The FPGA drives a fiber-coupled electro-optic modulator (EOM) with sinusoidal modulation, enabling fast sideband switching on both the $\SI{780}{\nano\metre}$ and $\SI{776}{\nano\metre}$ light.
Both carriers are detuned by $\SI{1.5}{\giga\hertz}$ and therefore negligible for the dynamics; only the first red sidebands drive the three-photon excitation and the subsequent detection via optical pumping.
The detection pulse is tuned to a $\pi$-pulse and can be activated with variable delay $t$, as pictured in Fig.~\ref{fig:1}f.
We repeat this pulse sequence $N_p$ times to increase the signal, with $N_p$ chosen such that the Mott insulator is not significantly degraded~\cite{sm}.
With the \SI{400}{\nano\second} excitation pulses used for the lifetime measurements, a single pulse creates on average about one excitation in the array, keeping it in the low-excitation regime.
At the end of the sequence, we image all atoms in $\ket{g'}$ by fluorescence through our high-NA objective, reconstructing the atomic distribution with single-site resolution~\cite{Sherson2010}.

\section{Coupling to out-of-light-cone states}

With the three-photon excitation in the $a_{370}$ lattice, we observe a lifetime of $\tau = 16.1(2.0)\,\tau_0$, more than an order of magnitude longer than that of a single atom (Fig.~\ref{fig:2}a).
This enhancement points to coupling to a mode outside the light cone.
The enhancement requires both the three-photon excitation and the short lattice spacing, as we show in the following reference measurements.
First, we keep the short lattice spacing but populate $\ket{e}$ with a single-photon excitation.
The excitation uses the normally incident $\SI{780}{\nano\metre}$ beam, thus imprinting a uniform phase pattern with quasimomentum $\vec{q}=0$.
In this setting, the excitation decays with a lifetime of $\tau=1.24(16)\,\tau_0$, close to the $0.94\,\tau_0$ predicted for the weak superradiance of this mode at a lattice spacing of $\SI{370}{\nano\metre}$.

Next, we switch to a non-magic lattice with a larger lattice spacing of $a_{532} = \SI{532}{\nano\metre}$ and repeat both the single-photon and three-photon measurements~\citesm{}.
For the single-photon excitation at $\vec{q}=0$, we find a longer lifetime, $\tau = 1.66(16)\,\tau_0$, consistent with the weak subradiance expected for this mode (inset of Fig.~\ref{fig:2}b) and with linewidths similar to those measured previously in~\cite{Rui2020,Srakaew2023}.
At this larger spacing, the in-plane momentum imprinted by the three-photon excitation folds back \textit{inside} the light cone. Accordingly, we find a lifetime of $\tau = 1.44(41)\,\tau_0$ (Fig.~\ref{fig:2}b), similar to the single-photon value.
This subradiance, less than a factor of two in lifetime, is qualitatively different from the out-of-light-cone case.
While subradiant modes inside the light cone suppress emission through collective interference, they remain coupled to momentum-matched free-space modes and therefore always possess a substantial radiative linewidth.
An excitation outside the light cone has no such mode to couple to.
These reference measurements also rule out two simpler explanations for the extended lifetime.
First, the $\SI{480}{\nano\metre}$ beams remain on during the wait time and admix about $\SI{4}{\percent}$ of the long-lived Rydberg state $\ket{r}$ to $\ket{e}$.
This admixture lengthens the decay by only a few percent, and it is the same in both lattices.
Second, all four measurements use the same detection transition, so that a detection artifact would appear in each of them.
We test the collective origin of the enhancement further below, by reducing the filling of the array (Fig.~\ref{fig:4}).

\section{Phase coherence}

\begin{figure*}[t!]
    \centering
    \includegraphics{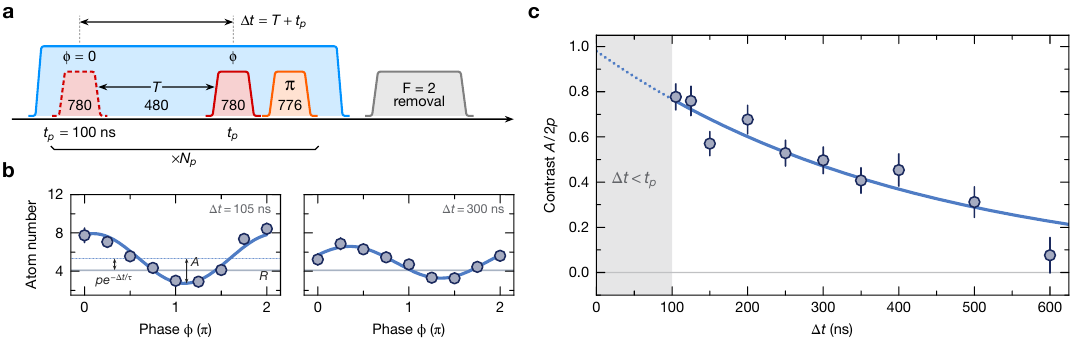}
    \caption{
    \textbf{Coherence of the excitation.}
    \textbf{a} Pulse scheme for the two-pulse interference sequence. Two pulses of length $t_p = \SI{100}{ns}$ are separated by a variable time $T$, and immediately followed by the detection pulse. The delay used throughout is the one between the pulse midpoints, $\Delta t = T + t_p$. The FPGA controls the phase $\phi$ of each pulse. The first is set to zero, the second varied continuously over $[0, 2\pi]$. A reference measurement with the first pulse removed gives the single-pulse signal $R$, solid gray line in (b), and we verify that varying the phase has no influence in that case.
    \textbf{b} Interference fringes at two delays; the solid line is the joint fit of all delays, with a single phase accounting for a global detuning (see \citesm{}). The fringe has amplitude $A$, and its offset lies above the reference $R$ by the population $p\,e^{-\Delta t/\tau}$ that survives from the first pulse.
    \textbf{c} Contrast $A/2p$ versus the delay, with $p$ the number of excitations created by a single pulse, accumulated over $N_p$ repetitions, obtained from the offsets of (b) after removing the background, see \citesm{}. The solid line is an exponential fit with decay time $\SI{409\pm57}{ns} = 15.6(2.2)\,\tau_0$, dotted in the shaded region $\Delta t < t_p$ where the pulses overlap and the model does not apply.
    }
    \label{fig:ramsey}
\end{figure*}

To test whether the long-lived excitation also remains coherent, we let it interfere with a second excitation of controlled phase.
We apply two three-photon pulses separated by a variable delay, and vary the phase $\phi$ of the second pulse relative to the first over $2\pi$ (Fig.~\ref{fig:ramsey}a).
Each pulse is weak and adds a small excitation amplitude to the array, with a phase set by the drive.
If the amplitude written by the first pulse is still coherent when the second arrives, the two add or cancel depending on $\phi$, and the number of excitations oscillates with $\phi$.
The sequence resembles Ramsey interferometry, but with a small pulse area $\theta = \Omega_{3\gamma} t_p \approx \pi/40$ in place of $\pi/2$ pulses, which keeps the array in the weak-excitation regime.
A photon-echo sequence, which would refocus static dephasing, is not feasible here. At our three-photon Rabi frequency, the required $\pi$-pulse would last about $\SI{4}{\micro\second}$, an order of magnitude longer than the lifetime of the excitation.

At short delays, we indeed observe this oscillation (left panel of Fig.~\ref{fig:ramsey}b). At the appropriate phase, the signal dips below the single-pulse reference, so that two pulses leave fewer excitations than one.
The second pulse can remove population only by interfering destructively with what survives of the first. This directly shows that the excitation retains the imprinted phase.

The amplitude of the fringe measures how much of the imprinted coherence survives the delay.
Since the pulses are not short compared to the delay,
and a weak pulse creates the excitation on average at its center, we define the delay $\Delta t$ between the pulse midpoints.
Each pulse alone creates $p$ excitations, so that the fringe amplitude $A$ would reach $2p$ in the absence of decoherence and decay. We therefore define the contrast as $A/2p$.
A single exponential fit of the contrast over the full measured range, $\Delta t = 105$--$\SI{600}{\nano\second}$, gives a coherence time
$T_\text{coh} = \SI{409\pm57}{ns} = 15.6(2.2)\,\tau_0$ (solid line in Fig.~\ref{fig:ramsey}c).
If the drive excited a single mode, the coherence would be limited only by population loss.
The fringe amplitude would follow the excitation amplitude, which decays half as fast as the population, so one would expect twice the measured lifetime, $2\,\tau \simeq 32\,\tau_0$.
We attribute the shorter measured $T_\mathrm{coh}$ to the overlap of the imprinted spin wave $\ket{\psi}_{\vec q}$ with a narrow band of eigenmodes of the array, rather than with a single one.
Even in a perfect array of finite size, the drive addresses several neighbouring modes, all of them long-lived, as discussed below. Vacancies and the residual motion of the atoms spread the drive further, over modes that differ in energy and, by more than an order of magnitude, in decay rate.
The population counts only what survives and is therefore set by the longest-lived modes. The fringe amplitude, in contrast, is the coherent sum of all addressed modes.
The faster-decaying modes drop out of this sum, and modes of different energy accumulate different phases, so that their contributions partly cancel.
The coherence time therefore falls below $2\tau$.
The same imperfections also broaden the excitation spectrum, which we examine next.

\section{Excitation spectrum}


\begin{figure}[t!]
    \centering
    \includegraphics{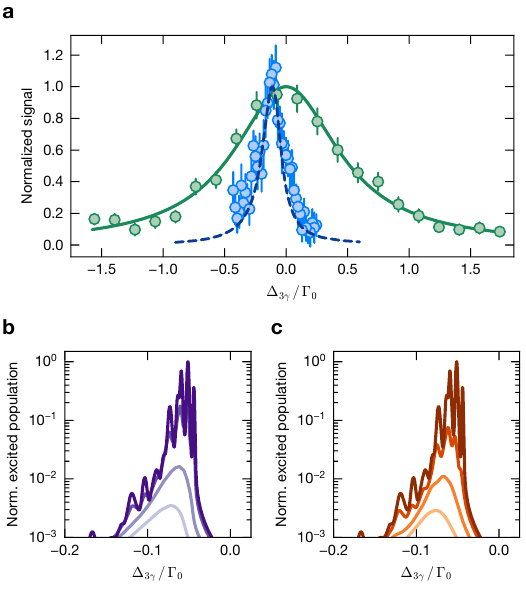}
    \caption{
    \textbf{Excitation spectrum.}
        \textbf{a} Scanning the detuning of the third photon, we observe a clear narrowing of the $\vec{q} = \vec{k}_\text{eff}$ spectral signal (blue). It can be compared to the single-atom line (green), obtained from a dilute cloud with the $\SI{780}{nm}$ first photon alone ($\Delta_{3\gamma}$ represents the detuning of the red photon there), correcting for the AC Stark shifts~\citesm{}. 
        We do not observe the substructure expected from the multiple modes that are excited, which is washed out by vacancies and residual motion along the vertical direction. Error bars denote the standard error of the mean (s.e.m.).
        The green solid line is a Lorentzian fit to the data. The width quoted in the text for the blue signal comes from a Lorentzian fit as well, not shown here for clarity. Both signals are normalized by the maximum of the fit. The blue dashed line is obtained from a numerical simulation of a driven array as described in~\citesm{}.
        \textbf{b} Predicted substructure of the different excited modes. An array with no vertical motion and no vacancies leads to a comb of modes. A finite filling (filling fractions 1, 0.99, 0.95, 0.9 in order of increasing brightness, with $\eta_z$, the vertical Lamb-Dicke parameter~\citesm{}, set to 0) washes these modes out.
        \textbf{c} Residual motion along the vertical direction (filling fraction 1, $\eta_z = 0, 0.1, 0.2, 0.3$ in order of increasing brightness). Combining these effects (filling fraction of 0.9, $\eta_z=0.3$) with power broadening gives the blue dashed line in (a), in reasonable agreement with the experiment. All numerical data is obtained for an array of $20\times20$ atoms~\citesm{}.
        }
    \label{fig:3}
\end{figure}

We vary the detuning $\Delta_{3\gamma}$ of the final photon with respect to the three-photon resonance, and set the delay time of the subsequent $\SI{776}{nm}$ detection pulse to zero throughout.
We use $\SI{3}{\micro\second}$ excitation pulses to reduce Fourier broadening, at the cost of a few excitations in the array rather than one.
We observe a full width at half maximum of $\SI{1.6\pm0.2}{\mega\hertz}$, much narrower than the natural linewidth of $\SI{6.07}{\mega\hertz}$, a clear signature of the subradiant nature of the excitations.
We find the spectral feature shifted by $\SI{-0.70\pm0.10}{\mega\hertz}$ from the single-atom reference, a collective Lamb shift~\cite{Meir2014, Glicenstein2020, Hofer2025}, in agreement with the $\SI{-0.68}{\mega\hertz}$ center of our numerical model (dashed line in Fig.~\ref{fig:3}a).

The measured width is an upper bound on the collective linewidth, since the finite pulse duration and the strength of the drive both broaden the line.
Even at the small three-photon Rabi rate employed~\citesm{}, the collective character of the excitation strongly enhances saturation and many-body effects.
Including these effects, our numerical model gives a full width at half maximum of $\SI{1.14}{\mega\hertz}$ at the power used~\citesm{}.
%

In an ordered finite array of extent $L$, the modes are standing waves, spaced in quasimomentum by about $\pi/L$~\cite{Asenjo-garcia2017, Rusconi2021}. The drive is a plane wave truncated to the same extent and therefore spreads over a momentum range of $\pm2\pi/L$.
It thus addresses about ten modes around $\vec{k}_\text{eff}$. Their energies cover a range far larger than the width of each individual line, so that an ideal array would show a resolved comb of lines.
In our spectrum, however, this substructure is washed out.
Imperfections in the array, such as vacancies and residual motion, especially along the vertical direction, broaden each line beyond its energy spacing (theory simulations, Fig.~\ref{fig:3}b and \ref{fig:3}c).
A second-order cumulant expansion~\citesm{} that accounts for the finite filling, the position spread of the atoms and the drive strength reproduces the observed lineshape (dashed line in Fig.~\ref{fig:3}a).

\section{Limits to lifetime}

\begin{figure}[t!]
    \centering
    \includegraphics{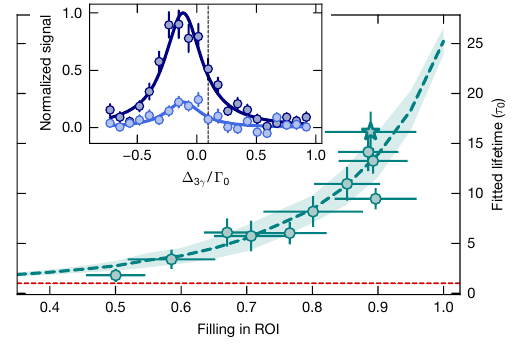}
    \caption{
    \textbf{Dependence of lifetime on filling.}
    Measured lifetime as a function of the filling of the initial Mott insulator.
    The lifetime decreases with decreasing filling and approaches the natural lifetime (red dashed line) at the lowest fillings.
    Error bars denote the uncertainty of the lifetime fit and the standard deviation of the filling, obtained from reference shots.
    The theoretical expectation (dashed line, with its standard deviation as shaded band), obtained from second-order cumulant dynamics at the experimental drive strength, reproduces the measured trend and lets us extrapolate to perfect filling.
    The star marker indicates the data shown in Fig.~\ref{fig:2}.
    The inset shows spectra at high (dark blue, approximately $90\%$) and low (light blue, approximately $55\%$) filling. The line broadens slightly at low filling, but the resonance does not shift.
    The vertical dashed line marks the operating point of the lifetime measurements, which lies within the Fourier- and power-broadened width of the line.
    Error bars in the inset denote the standard error of the mean (s.e.m.).
        }
    \label{fig:4}
\end{figure}

We next investigate what limits the lifetime of the out-of-light-cone excitation.
The finite filling is a natural candidate, since the suppression of the decay relies on interference across the periodic array.
Vacancies break the translational symmetry and thereby open radiative channels for the otherwise protected state.
To test the filling-dependence, we controllably remove atoms before preparing them in $\ket{g}$, by driving the $\ket{5\mathrm{S}_{1/2},F=1,m_F=-1} \leftrightarrow \ket{g}$ microwave transition for a variable duration, and pushing out the transferred atoms.
Indeed, we observe a pronounced reduction of the lifetimes with decreasing filling, slowly approaching the single-atom lifetime (Fig.~\ref{fig:4}).
The measured dependence is in good agreement with the theoretical predictions~\citesm{}.
Enhanced lifetimes survive down to half filling, which we attribute to patches of locally high filling that can still sustain out-of-light-cone excitations~\cite{rusconi2026}.
We further check qualitatively the influence of reduced filling on the excitation spectrum.
We observe a reduction in signal strength and a broadening of the line, while the resonance does not shift significantly compared to its width, in agreement with our linear-response simulations~\citesm{}.
According to our simulations~\citesm{}, vacancies and the residual motion normal to the array each restrict the lifetime to tens of $\tau_0$, and together they account for the measured value.
%
%
%
%

\section{Discussion \& outlook}


In this work, we have demonstrated the direct coherent excitation of long-lived collective states with an imprinted phase pattern outside the light cone.
The lifetime could be extended further by increasing the filling of the Mott insulator and, with a magic wavelength along the vertical axis, by a deeper lattice with a smaller Lamb-Dicke parameter~\cite{Ballantine2020, Nielsen2026}.
Beyond these imperfections, the lifetime could be improved further by a weaker drive~\cite{sm}, ideally operating in the single-photon limit.
More fundamentally, tilting the in-plane $\SI{480}{nm}$ beam out of the array plane would move the imprinted quasimomentum towards the corner of the Brillouin zone.
There, the addressed modes are even longer-lived and more uniform in decay rate~\cite{Asenjo-garcia2017, Rusconi2021}. 
Local addressing~\cite{Weitenberg2011} could further match the drive to a single collective mode, lifting the coherence time to its ceiling of twice the lifetime.
The coherent multi-photon process demonstrated here can be readily adapted to prepare a single excitation deterministically.
Tuning the first two photons into two-photon resonance with the Rydberg state would create a single Rydberg excitation, shared among all atoms within a blockade radius~\cite{Srakaew2023}.
A subsequent pulse of the third photon~\cite{Cech2023} would then transfer this excitation to $\ket{e}$ and imprint the quasimomentum outside the light cone. For a higher-lying Rydberg state, the blockade radius could span the entire array.
Such a stored single excitation would act as a single-photon source, with the emission direction set by the quasimomentum at release~\cite{Asenjo-garcia2017, Rubies-Bigorda2022, Cech2023, Ballantine2020,Porras2008}.
For the release~\cite{Ferioli2021}, one could adapt the scheme of~\cite{He2020} and use Bragg-like scattering between two beams at $\SI{776}{\nano\metre}$, crossed at $\approx\SI{90}{\degree}$, to shift the quasimomentum back inside the light cone.
Such a scheme requires an additional in-plane beam at $\SI{776}{\nano\meter}$, but is otherwise within direct reach of our apparatus.
A second layer of atoms would extend these possibilities further.
A single layer emits symmetrically, so that the photon is released forward or backward with equal probability.
In a bilayer~\cite{Ballantine2022}, tuning the two layers independently makes the emitted amplitudes interfere constructively in one direction and destructively in the other, and the release becomes unidirectional.
Two parallel arrays, each a near-perfect mirror, moreover form an optical cavity built from the atoms themselves~\cite{Castells-Graells2025, Pedersen2023}.
The non-radiative states of two such arrays can also be coupled through their intrinsic nonlinearity, realizing an entangling $\sqrt{\text{iSWAP}}$ gate between them~\cite{Rusconi2021}.
The coherent addressing of out-of-light-cone states demonstrated here is a prerequisite for all of these schemes.

%


\begin{acknowledgments}
    \vspace{1mm}
\textit{Note added.} During the completion of this manuscript, we became aware of related work demonstrating lattice-assisted preparation of coherent out-of-light-cone excitations in a sub-wavelength erbium atom array~\cite{Douglas2026b}. 
\textit{Acknowledgments:}
We acknowledge discussions with Wolfgang Ketterle, Ana Asenjo-Garcia, David Wei, Kritsana Srakaew, Simon Hollerith, Janne Ruostekoski, Nigel Cooper, Chris Nill, Sebastian Pucher, Philipp Schneeweiss, Christian Liedl and Felix Tebbenjohanns.
We thank Christian Kelm, Ewald Hedrich and Robert Koch for technical assistance with the FPGA and the EOM-control.
We acknowledge funding by the Max Planck Society (MPG) and the Deutsche Forschungsgemeinschaft (DFG, German Research Foundation) under Germany's Excellence Strategy--EXC-2111--390814868 and via Research Unit FOR 5522 under project number 499180199, and from the Munich Quantum Valley initiative as part of the High-Tech Agenda Plus of the Bavarian State Government.
This publication has also received funding under the Horizon Europe program HORIZON-CL4-2022-QUANTUM-02-SGA via the project 101113690 (PASQuanS2.1).
P.W. acknowledges funding through the Walter Benjamin program (DFG project 516136618).
S.A. acknowledges funding from the International Max Planck Research School (IMPRS) for Quantum Science and Technology.
C.C.R. acknowledges support from the European Union’s Horizon Europe program under the Marie Sk\l{}odowska Curie Action LIME (Grant No. 101105916).
D.G. acknowledges funding from the Munich Quantum Valley initiative as part of the High-Tech Agenda Plus of the Bavarian State Government.
\textit{AI use declaration:} Claude Opus 5.5 (Anthropic) was used during this work to assist with code development and optimization, and to perform numerical simulations and cross-checks as described in the Supplementary Information. All code was reviewed by the authors. Claude Opus 5.5 and Fable 5.2 (Anthropic) were used for grammar and language refinement. These models were used between September and December 2026. The authors take full accountability for the content of this manuscript.
\end{acknowledgments}


\bibliography{references}
\clearpage



\setcounter{section}{0}
\setcounter{equation}{0}
\setcounter{figure}{0}
\setcounter{table}{0}
\renewcommand{\theequation}{S\arabic{equation}}
\renewcommand{\thefigure}{S\arabic{figure}}
\renewcommand{\thetable}{S\arabic{table}}
\renewcommand{\thesection}{S\arabic{section}}
\renewcommand{\theHequation}{Sequation.\arabic{equation}}
\renewcommand{\theHfigure}{Sfigure.\arabic{figure}}
\renewcommand{\theHtable}{Stable.\arabic{table}}
\renewcommand{\theHsection}{Ssection.\arabic{section}}


\title{
    Supplementary information for: \\
    \papertitle{}
}
\maketitle


\section{Experimental calibrations and data evaluation}

\subsection{Fast pulse generation}

\begin{figure*}[t]
    \centering
    \includegraphics{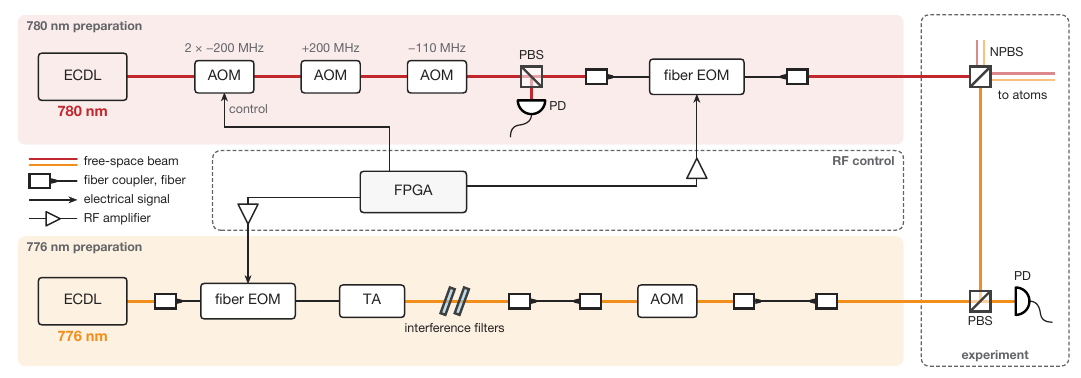}  
    \caption{ 
    \textbf{Scheme of the electronic and optical setup to generate light pulses with nanosecond control.}
    An FPGA, at the center of the scheme, sends amplified bursts of a $\SI{1.5}{\giga\hertz}$ sine wave to two EOMs, to control the $\SI{780}{\nano\metre}$ and $\SI{776}{\nano\metre}$ beams pictured in Fig.~\ref{fig:1}e.
    The $\SI{776}{\nano\metre}$ beam is amplified by a tapered amplifier (TA), followed by interference filters to suppress the amplified spontaneous emission background.
    An acousto-optic modulator (AOM) gates the light around the pulse sequence indicated in Fig.~\ref{fig:1}f.
    In the $\SI{780}{\nano\metre}$ beam path, several AOMs allow us to adjust the frequency of the beam.
    The first one is further switched by the FPGA, so that the carrier reaches the atoms for as short a time as possible, about $\SI{50}{\nano\second}$ before and after the EOM pulse.
    A photodiode (PD) in each path provides the signal for intensity stabilization.
    On the $\SI{780}{\nano\metre}$ path it is picked off before the fiber, since the beam is attenuated further downstream to a power too low to measure reliably.
    The two beams are independently fiber-coupled, and combined on a non-polarizing beamsplitter (NPBS) before being sent onto the atoms.
    }
    \label{fig:SI_FPGA}
\end{figure*}

The nanosecond light pulses at $\SI{780}{\nano\meter}$ and $\SI{776}{\nano\meter}$ used throughout this work are generated with the combination of a field programmable gate array (FPGA) and two fiber-coupled electro-optical modulators (EOMs), illustrated in Fig.~\ref{fig:SI_FPGA}. The FPGA produces point-by-point sine waves, with a resolution of $\SI{0.2}{\nano\second}$. The frequency is set to $\SI{1.5}{\giga\hertz}$, and the amplitude is tuned to maximize the proportion of the first sideband to achieve the highest Rabi rates. Throughout this article, only the first red sidebands of the EOMs were used. The light frequencies were tuned to the resonant conditions by appropriately choosing the laser lock point relative to an ultra-low expansion (ULE) cavity. The carrier is then detuned by $\SI{1.5}{\giga\hertz}$ from the atomic resonance, and is additionally gated by an acousto-optic modulator (AOM) (Fig.~\ref{fig:SI_FPGA}).

\begin{figure*}[t]
    \centering
    \includegraphics{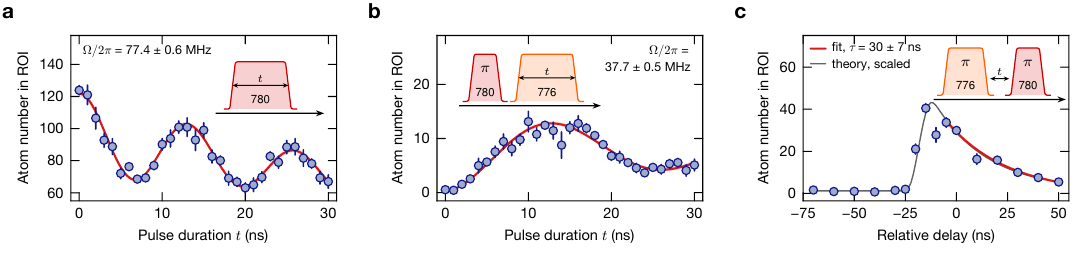}  
    \caption{
    \textbf{Fast pulse generation and calibration.}
        \textbf{a} Rabi flopping on the D2 line, driving the $\ket{g} \leftrightarrow \ket{e}$ transition.
        \textbf{b} Rabi flopping of the detection laser at $\SI{776}{nm}$, driving the $\ket{e} \leftrightarrow \ket{d}$ transition. Fits are shown in solid red lines, and allow us to extract the Rabi rates.
        \textbf{c} Calibration of the relative offset between the two pulses. We reproduce the natural lifetime with our fit (red) to the exponential decaying slope. The observed curve agrees very well with a four-level simulation (gray, solid line, see subsection \hyperref[sec:ExDet]{Excitation detection}).
        Insets in each panel show the pulse scheme employed for the respective measurement.
        All error bars denote the standard error of the mean (s.e.m.).
        }
    \label{fig:SI_fast_pulses}
\end{figure*}

The power of the resonant $\SI{780}{\nano\metre}$ light is calibrated on the atoms through Rabi flopping, as pictured in Fig.~\ref{fig:SI_fast_pulses}a. 
Here, a single pulse is applied, after which the lattice is ramped down such that the atoms heated by the drive leave the region of interest (ROI) before imaging.
We fit the data with a two-level model of the $\ket{g}\leftrightarrow\ket{e}$ transition, in which the signal is the atom number reduced by two contributions.
The excited-state population gives the oscillation, while its integral over time, which counts the photons scattered so far, gives the slow loss of the atoms that heating has driven out of the trap.
The Rabi frequency is the only parameter entering the populations; the weight of each contribution, an overall amplitude and an offset are left free.
The $\SI{776}{\nano\metre}$ detection laser is calibrated in the same way, by Rabi flopping on the $\ket{e}\leftrightarrow\ket{d}$ transition (Fig.~\ref{fig:SI_fast_pulses}b), with the data fitted to a damped cosine, $-\mathcal{A} \cos \left( \Omega t\right) e^{- \gamma t} + c$, the exponential accounting for the natural decay of the atoms. The signal is read out as in the rest of this work: the atoms transferred to $\ket{d}$ decay into $F=1$, and a resonant push-out removes those left in $F=2$ before imaging.
Due to the fast timescales at stake, a careful calibration of the different delay lines is necessary. 
Only the difference in delay between the $\SI{780}{\nano\meter}$ and $\SI{776}{\nano\meter}$ paths matters. 
This timing is measured through the atomic signal, by varying the overlap between the two pulses (Fig.~\ref{fig:SI_fast_pulses}c). 

For the smaller Rabi frequencies of the $\SI{780}{\nano\metre}$ beam relevant to this work, the light intensity was calibrated using a Ramsey-type sequence. Light detuned by $\Delta$ is shone on the atoms for a variable amount of time, and the Rabi frequency $\Omega$ is deduced from the resulting oscillation frequency, $\Omega^2/(4 \Delta)$~\cite[see supplementary information of][for details]{Zeiher2016}.

\subsection{Reconstruction}

Our microscope objective has a numerical aperture of 0.68~\cite{Sherson2010}, and we measure a resolution $r \simeq \SI{740}{\nano\metre}$ at the imaging wavelength.
Yet, for the lattice spacing of $a = \SI{370}{\nano\metre}$ used in this work, this resolution leads to a large overlap of the fluorescence signal between adjacent sites.
Most quantum gas microscopes operate with a ratio $r/a$ between $1$ and $1.5$~\cite{Impertro2023}, while our setup sits close to 2.
Thus, more advanced reconstruction algorithms are necessary.
We use the so-called ``Mikado'' reconstruction, developed in refs.~\cite{Cheneau2025, Cheneau2026}.
The core principle is a Bayesian estimator of the brightness of all sites at once, which labels them as empty, filled or still undecided, assigning the ``easy'' ones first and iterating.
We further benchmarked the reconstruction against a neural-network-based approach~\cite{Impertro2023}, which showed good agreement.

\subsection{Data evaluation}

\subsubsection{Fitting function}

\begin{figure*}
  \begin{minipage}[c]{0.5\textwidth}
    \centering
    \small
    \begin{tabular}{@{}c@{\hspace{0.4em}}lccc@{}}
      \toprule
      & Model & $\chi^2_\mathrm{red}$ & $\tau$ (ns) & $\beta\,/\,w$ \\
      \midrule
      \textcolor[HTML]{007FFF}{\rule[0.5ex]{1.2em}{1pt}} & Single exp. & $1.17$ & $393 \pm 50$ & -- \\
      \textcolor[HTML]{928FC3}{\rule[0.5ex]{1.2em}{1pt}} & Double exp. & $0.90$ & $470 \pm 70$ & $0.699 \pm 0.088$ \\
      \textcolor[HTML]{582F93}{\rule[0.5ex]{1.2em}{1pt}} & Stretched exp. & $0.89$ & $278 \pm 59$ & $0.63 \pm 0.10$ \\
      \bottomrule
    \end{tabular}
  \end{minipage}%
      \begin{minipage}[c]{0.5\textwidth}
      \centering
      \includegraphics{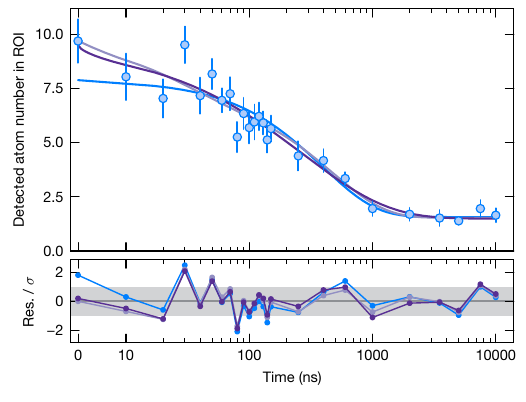}
    \end{minipage}
    \caption{\textbf{Influence of the fit function.}
    We study the influence of the fit function on the observed lifetimes (see table). 
    We apply the following fit functions: single exponential $\mathcal{A}\,e^{-t/\tau} + c$, double exponential $\mathcal{A}\,[w\,e^{-t/\tau} + (1-w)\,e^{-t/\tau_0}] + c$ with $\tau_0 = \SI{26.2}{ns}$ fixed, and stretched exponential $\mathcal{A}\,e^{-(t/\tau)^{\beta}} + c$ with free $\beta$. 
    Note that $\tau$ denotes a different quantity in each model: the $1/e$ time for the single exponential, the slow-component time constant for the double exponential, and the $1/e$ point of the stretched curve. 
    All error bars denote the standard error of the mean (s.e.m.).
    The lower panel shows the residuals normalized by each point's s.e.m.\ ($\sigma$).  
    Fit results for each function are stated in the table. 
    Note that the time axis is linear $< \SI{10}{\nano\second}$ and logarithmic otherwise.
    }
  \label{fig:SI_fitting}
\end{figure*}

Throughout this paper, we use a single fitting function to determine the different lifetimes, namely the exponential $f(t) = \mathcal{A} \exp(-t/\tau) + c$, with $\tau$ the extracted lifetime.
It corresponds to the decay of the population in a two-level system, hence is the natural function to model the data.
Yet, we want to verify in this section that applying different fitting functions does not alter the observed lifetime enhancement.
In particular, we consider the possibility of a residual $k_\parallel = 0$ coupling in the array, modelled by the sum of two exponential functions $f(t) = \mathcal{A}[w\exp(-t/\tau) + (1-w)\exp(-t/\tau_0)] + c$.
We further consider a stretched exponential $\mathcal{A}\exp[-(t/\tau)^{\beta}] + c$, which describes a decay averaged over a distribution of rates rather than a single one, as expected when several modes are addressed.
The fitted $\beta$ below unity reflects the spread of that distribution, $\beta = 1$ recovering the single-rate case.
The results are presented in Fig.~\ref{fig:SI_fitting}, showing that all functions lead to a reduced chi-square ($\chi^2_\text{red}$) close to 1, as well as long-lived extracted $\tau$. 
The quoted $\tau$ differ only because the symbol parametrizes a different quantity in each model: all three return a mean lifetime between $\SI{335}{}$ and $\SI{400}{\nano\second}$, more than an order of magnitude above $\tau_0$, so the qualitative observation of enhanced lifetimes does not depend on the choice of fit function.

\subsubsection{Region of interest}

\begin{figure*}[t]
    \centering
    \includegraphics{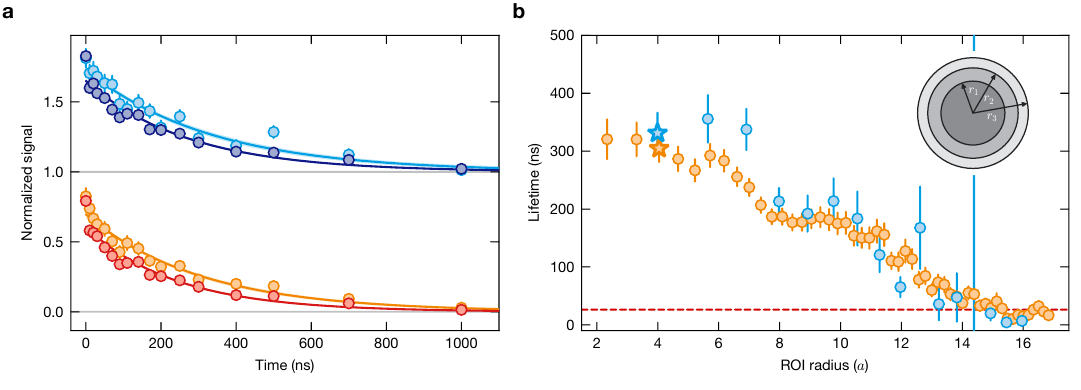}  
    \caption{
    \textbf{Microscopic lifetime study; reconstruction vs. fluorescence.}
        In \textbf{a} we illustrate the impact of the analysis region of interest (ROI) size on the lifetime curves, comparing counting atoms in the full image (dark curves) vs. in a ROI with a radius of 4 sites (lighter curves). In addition, we compare evaluating the reconstructed images (blue, offset for clarity) to using the bare fluorescence levels (red). While using a smaller ROI discards quickly decaying, isolated atoms at short times, changing the analyzed signal from reconstructed occupation to fluorescence has no significant influence on the extracted lifetime. Panel \textbf{b} systematically investigates the impact of changing the ROI windows on the fitted lifetime. Here, we compute the single-exponential lifetime fit on the signal integrated within annuli of given outer radius (ROI radius), with the inner radius defined by the previous data point, so that the annulus area remains constant (see inset). We compare reconstruction (blue) with fluorescence signals (orange) and find a strong, step-wise dependence of the lifetime on the radius that approaches the natural lifetime (red dashed line) at the cloud edge.  Data shown in (a) is marked in (b) by a star-shaped marker.}
    \label{fig:SI_ROI_analysis}
\end{figure*}

For the data presented in this paper, the signal has been evaluated within a given region of interest.
The goal of our analysis is to remove isolated atoms, at the boundary and outside of the Mott insulator, which do not participate in the cooperative behavior of the cloud.
Thus, we use a circular ROI with a fixed center determined by the mean position of the cloud, and radius set to 10 sites.
The influence of such a choice is evaluated in Fig.~\ref{fig:SI_ROI_analysis}, where the lifetime is estimated in different parts of the cloud, for both the raw fluorescence signal and the reconstructed atomic population.
As expected, including all detected atoms leads to faster decay at short times, while the long exponential tail remains. 
However, the fitted lifetime decreases towards the edge of the cloud (Fig.~\ref{fig:SI_ROI_analysis}b), approaching the natural lifetime.

\subsubsection{Ramsey contrast}

We detail here the protocol and data analysis leading to Fig.~\ref{fig:ramsey}.
For each delay $\Delta t_i$ between the pulses, the phase $\phi$ of the second pulse is varied over a full turn, while that of the first pulse is kept fixed.
The fringes are then fitted jointly to $A_i\cos(\phi + \phi_0 - \Delta_{3\gamma}\,\Delta t_i) + c_i$, with the amplitude $A_i$ and the offset $c_i$ free for each delay, but a single $\phi_0$ and a single $\Delta_{3\gamma}$ for the whole dataset.
This model takes into account the winding of the phase during the delay $\Delta t$ due to the detuning $\Delta_{3\gamma}$ of the three-photon drive from the atomic transition, which need not be zero (see Eq.~\eqref{eq:H_dd}).
We obtain $\Delta_{3\gamma}/2\pi = \SI{0.65 \pm 0.06}{\mega\hertz}$, while $\phi_0$ is a fixed instrumental offset, common to all delays.
Written out in full, the signal at delay $\Delta t$ is
\begin{equation*}
\begin{split}
n(\phi, \Delta t) = \; & p\, e^{-\Delta t/\tau} + p' + b_0 \\
& + 2 p\, \mathcal{C}(\Delta t) \cos(\phi + \phi_0 - \Delta_{3\gamma}\,\Delta t),
\end{split}
\end{equation*}
where $p$ and $p'$ are the detected signals accumulated from each of the two pulses over the $N_p$ repetitions, and $b_0$ a background independent of the pulses.
As the two pulses are identical, $p' = p$, this allows us to write the fringe amplitude as $2p\,\mathcal{C}(\Delta t)$, with $\mathcal{C}$ the contrast of Fig.~\ref{fig:ramsey}c.
Thus, the single-pulse reference yields $R = p' + b_0$, and the contrast is then $\mathcal{C}_i = A_i / 2p$.
The value of $p$ is determined by fitting the difference $c_i - R$, which gives directly $p\, e^{-\Delta t/\tau}$.
Here, $\tau$ is a lifetime fitted on this dataset alone, $\SI{404 \pm 88}{\nano\second}$, consistent with the value of Fig.~\ref{fig:2}a, and yielding $p = \num{1.67\pm0.20}$.
Note that the stated coherence time does not rely on the value of $p$, since $p$ scales all the fitted amplitudes alike.

\subsubsection{Collective Lamb shift}

We extract the collective Lamb shift as the displacement of the three-photon resonance with respect to the single atom reference, shown in green in Fig.~\ref{fig:3}.
Both spectra are recorded under identical trapping conditions.
The $\SI{780}{\nano\metre}$ laser is locked onto a ULE cavity, which lets us measure the difference in the two resonances directly as $\SI{-2.47}{MHz}$.
The $\SI{480}{\nano\metre}$ beams, however, are present only for the three-photon drive.
Both are red-detuned from the $\ket{e}\leftrightarrow\ket{r}$ transition, the vertical beam by $\Delta+\delta$ and the in-plane beam by $\delta$, and shift $\ket{e}$ by $-\Omega_2^2/4(\Delta+\delta) = -\SI{1.19(7)}{\mega\hertz}$ and $-\Omega_3^2/4\delta =
-\SI{0.41(7)}{\mega\hertz}$~\cite{Zeiher2016}.
The $\SI{780}{\nano\metre}$ beam, blue-detuned by $\Delta$ in the three-photon case, shifts $\ket{g}$ and $\ket{e}$ in opposite directions and moves the resonance by a further $-\Omega_1^2/2\Delta = -\SI{0.172(4)}{\mega\hertz}$.
The three contributions act in the same direction and sum to $\SI{-1.77(10)}{\mega\hertz}$.
Excluding the effect of the light shift of all beams then yields a Lamb shift of $\SI{-0.70(10)}{MHz}$.

\subsection{Parameters and datasets}

In Table~\ref{tab:parameters} we summarize  the relevant experimental parameters.
The probe pulse duration of the $\SI{780}{\nano\metre}$ pulses is named $t_p$, whereas $t_d$ is the duration of the $\SI{776}{\nano\metre}$ detection pulse, equal to $\SI{13}{\nano\second}$ throughout.
$N_p$ corresponds to the pulse number; and num.\ points is the number of shots averaged per data point.
The Lamb-Dicke parameters are $\eta_{(z)} = \sqrt{\nu_R/\nu_{(z)}}$, with $\nu_R = h/2M\lambda^2 = \SI{3.77}{\kilo\hertz}$ the recoil frequency of the $\SI{780}{\nano\metre}$ transition, $M$ being the mass of $^{87}$Rb.
The trap frequency of a lattice of depth $s$ recoils is $\nu_{(z)} = 2\nu_L\sqrt{s}$, where $\nu_L = E_r/h$ is the recoil frequency of the lattice light, at $\SI{740}{\nano\metre}$ in plane for $a_{370}$ and at $\SI{1064}{\nano\metre}$ otherwise.
Several parameters are fixed, unless otherwise stated, and not listed in the table: the signal is evaluated in a circular ROI of radius 10 sites, the vertical lattice is held at approximately $115\,E_r^{532}$, and $\Delta \approx  2 \pi \times \SI{200\pm1}{\mega\hertz}, \delta \approx  2 \pi \times \SI{10\pm1}{\mega\hertz}, \Omega_1 \approx  2 \pi \times \SI{8.3\pm0.1}{\mega\hertz}, \Omega_2 =  2 \pi \times \SI{31.6\pm0.9}{\mega\hertz}, \Omega_3 =  2 \pi \times \SI{4\pm0.3}{\mega\hertz}$, where the indices $1$ to $3$ indicate the lasers involved in the three-photon transition, and $\Delta$, $\delta$ are the detunings to the intermediate states, see Fig.~\ref{fig:1}.
The Rabi frequencies of the $\SI{480}{\nano\meter}$ lasers, $\Omega_2, \Omega_3$ were calibrated from Autler-Townes splitting (ATS) spectra~\cite[see supplementary information of][for
details]{Srakaew2023}. The uncertainties on $\Delta$ and $\delta$ are systematic rather than statistical: they come from the slow drift of the ULE cavities and from the determination of the resonances.

\vspace{\baselineskip}
\begin{table*}
  \begin{ruledtabular}
    \begin{tabular}{llllllllll}
     shown in & drive & in-plane lattice & $\eta$ & $\eta_z$ & $p_F$ & $\Omega_{3\gamma}/(2\pi)$ & $t_p$ & $N_p$ & num. points \\
     \hline
     Fig.~\ref{fig:2}a & three-photon & $a_{370}$, $1000\,E_r^{370}$ & $0.12$ & $0.29$ & $\approx0.9$ & $\SI{131\pm20}{\kilo\hertz}$ & $\SI{400}{\nano\second}$ & {30} & {27} \\
     Fig.~\ref{fig:2}a & single-photon & $a_{370}$, $1000\,E_r^{370}$ &  $0.12$ & $0.29$ & $\approx0.9$ & --- & $\SI{400}{\nano\second}$ &  250 &  19 \\
     Fig.~\ref{fig:2}b & three-photon & $a_{532}$, $40\,E_r^{532}$ & $0.38$ &  $0.29$ &  $\approx0.9$ & $ \SI{131\pm20}{\kilo\hertz}$ & $ \SI{250}{\nano\second}$ &  200 &  52 \\
     Fig.~\ref{fig:2}b & single-photon & $a_{532}$, $40\,E_r^{532}$ & $0.38$ &  $0.29$ &  $\approx0.9$ & --- & $ \SI{250}{\nano\second}$ &  200 &  33 \\
     Fig.~\ref{fig:ramsey} & three-photon & $a_{370}$, $1000\,E_r^{370}$ & $0.12$ & $0.29$ &  $\approx0.9$ & $\SI{131\pm20}{\kilo\hertz}$ & $2\times\SI{100}{\nano\second}$ & 60 &  17 - 41 \\
     Fig.~\ref{fig:3} & three-photon & $a_{370}$, $1000\,E_r^{370}$ & $0.12$ & $0.29$ & $\approx0.9$ & $\SI{131\pm20}{\kilo\hertz}$ & $\SI{3}{\micro\second}$ & 10 &  37 \\
     Fig.~\ref{fig:3} & single-photon & $a_{370}$, $1000\,E_r^{370}$ & $0.12$ & $0.29$ & dilute & --- &  $\SI{400}{\nano\second}$ & 250 &  42 \\
     Fig.~\ref{fig:4} & three-photon & $a_{370}$, $1000\,E_r^{370}$ & $0.12$ & $0.29$ & $0.5 - 0.9$ & $\SI{131\pm20}{\kilo\hertz}$ & $\SI{400}{\nano\second}$ &  30 - 60 &  21 - 27 \\
     Fig.~\ref{fig:SI_fitting} & three-photon & $a_{370}$, $1000\,E_r^{370}$ & $0.12$ & $0.29$ & $\approx0.9$ & $\SI{131\pm20}{\kilo\hertz}$ &  $\SI{400}{\nano\second}$ &  60 &  23 \\
     Fig.~\ref{fig:SI_ROI_analysis} & three-photon & $a_{370}$, $1000\,E_r^{370}$ & $0.12$ & $0.29$ & $\approx0.9$ & $\SI{131\pm20}{\kilo\hertz}$ &  $\SI{400}{\nano\second}$ &  60&  94 \\
     Fig.~\ref{fig:SI_heating} & three-photon & $a_{370}$, $1000\,E_r^{370}$ & $0.12$ & $0.29$ & $\approx0.9$ & $\SI{131\pm20}{\kilo\hertz}$ & $\SI{400}{\nano\second}$ & var. &  10 \\
     Fig.~\ref{fig:SI_heating} inset & three-photon & $a_{370}$, $1000\,E_r^{370}$ & $0.12$ & $0.29$ & $\approx0.9$ & $\SI{131\pm20}{\kilo\hertz}$ & $\SI{400}{\nano\second}$ & var. &  22 - 38 \\
    \end{tabular}
  \end{ruledtabular}
  \caption{Experimental parameters for every dataset shown in the main text and in this supplement.} 
  \label{tab:parameters}
\end{table*}
\vspace{\baselineskip}

We calculate the three-photon Rabi rate, $\Omega_{3\gamma}$ according to $\Omega_{3\gamma} \approx \frac{\Omega_1 \Omega_2 \Omega_3}{4 \delta \Delta}$. It is derived starting from the rotating-wave approximation of a four-level Hamiltonian, by adiabatically eliminating the intermediate states. We use the following assumptions $2\abs{\Delta} \gg \Omega_1$, $2\abs{\delta} \gg \Omega_3$ and $2\sqrt{\abs{\delta\Delta}} \gg \Omega_2$, leading to the resonant Hamiltonian $\hat H = \frac{\hbar \Omega_{3\gamma}}{2}\left(|e\rangle\langle g| + \mathrm{h.c.}\right)$. Note that $\Omega_{3\gamma}$ corresponds to a single-atom coupling. Driving collective modes leads to an effective enhancement by a factor $\sqrt{N_\text{at}}$, with $N_\text{at}$ the number of atoms addressed. This factor leads to the power broadening discussed in Fig.~\ref{fig:3}.

\begin{figure*}[t]
    \centering
    \includegraphics{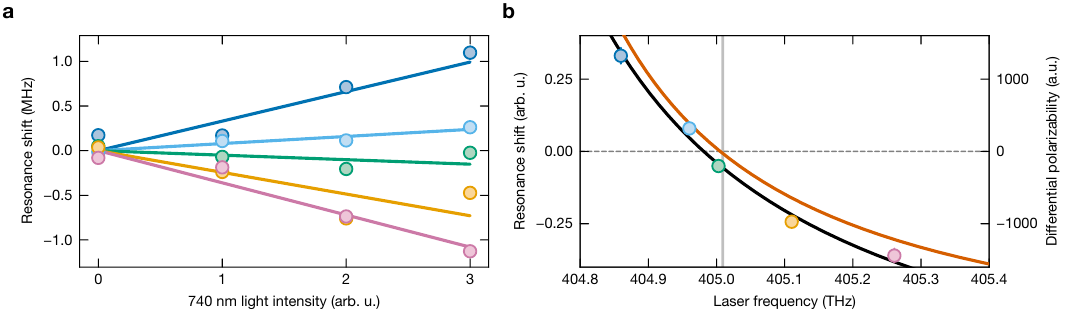}  
    \caption{
    \textbf{Magic wavelength measurement.}
        \textbf{a} Resonance shifts for different lattice laser frequencies as a function of the lattice beam power.
        \textbf{b} Differential light shift as a function of lattice frequency. We fit with a model function (black) to extract the position of the magic wavelength. We compare with predictions using the ARC package~\cite{arc} (orange), after correcting a typographical error in the code (v3.10.2) that makes the tensor polarizability exceed the standard expression~\cite{Mitroy2010} by a factor of $\sqrt{6/5}$. The vertical gray line marks the operating range for all other measurements.
        All error bars denote the standard error of the mean (s.e.m.).
        }
    \label{fig:SI_magic_wavelength}
\end{figure*}

\subsection{System preparation}

Experiments start from a Mott insulator (MI) of bosonic $^{87}\mathrm{Rb}$ atoms in $\ket{F = 1, m_F = -1}$ loaded into a single-layer of a three-dimensional optical lattice. 
A quantization field of around $\SI{3.3}{G}$ is applied along the vertical direction to separate the different $m_F$ states. 
In the vertical direction, a wavelength of $\SI{1064}{\nano\metre}$ is used to achieve a lattice spacing of $\SI{532}{\nano\metre}$ whereas for both retro-reflected in-plane lattices we use light at the magic wavelength of approximately $\SI{740}{\nano\metre}$ as discussed below, resulting in a lattice spacing of $\SI{370}{\nano\metre}$. 
Alternatively, for some reference measurements, we employ in-plane lattices with a spacing of $\SI{532}{\nano\metre}$.
The in-plane lattices are then ramped to their final depth of approximately $1000 \, E_r^{370}$ (or approximately $40 \, E_r^{532}$) before employing a Landau-Zener type microwave (MW) transfer to $\ket{F = 2, m_F = -2}$.
We apply an additional repumping pulse to transfer any leftover population in $F = 1$ to $F = 2$, significantly reducing the background and thus improving our signal-to-noise ratio. 
The residual background likely originates from off-resonant scattering of the excitation and detection light, from decay through $\ket{r}$, and from incomplete microwave transfer and repumping.
Next, we ramp the vertical lattice to its target value of approximately $115 \, E_r^{532}$ before exciting the atoms with the three-photon (single-photon) excitation scheme, followed by the detection pulse at $\SI{776}{nm}$ as outlined in Fig.~\ref{fig:1}f. 
This excitation and detection procedure is repeated $N_p$ times to boost the signal strength while taking great care to not degrade the cloud too much, see Fig.~\ref{fig:SI_heating}.
Afterwards, we slowly ramp the vertical lattice back down to facilitate the push-out of all atoms left in $F = 2$ via a resonant push-out pulse before ramping all lattices to the imaging configuration and imaging the leftover atomic occupation.

The light at 480 nm is derived from a VECSEL laser locked to a ULE cavity. 
Two AOMs are employed to create the required frequency shift between the vertical path and the in-plane beam responsible for imprinting the phase pattern to access the out-of-light-cone state.

\subsection{Magic wavelength measurement}

Rubidium atoms feature a transition at $\SI{741.02}{\nano\metre}$ between the states $5\mathrm{P}_{3/2}$ and $7\mathrm{S}_{1/2}$. Close to this line the polarizability of $\ket{e}$ varies steeply and crosses that of $\ket{g}$. Arora et al.~\cite{Arora2007} calculated a magic wavelength at $\SI{740.07\pm0.01}{\nano\metre}$ for the states $5\mathrm{S}_{1/2}$ and $5\mathrm{P}_{3/2}$. However, this prediction is restricted to $\pi$-polarized light along the quantization axis, meaning it only considers excited states with $\abs{m_J} = 1/2$. 

In order to have magic trapping of the $\ket{g}$ and $\ket{e}$ states, we consider a different geometry: while the quantization axis is along the vertical direction, the polarization of the lattices is linear, and set in plane. Then, half of the light corresponds to a $\sigma^+$ component, allowing for the transition of $\ket{e}$, which has $m_J=-3/2$, to $7\mathrm{S}_{1/2}$, $m_J=-1/2$, to contribute to the polarizability of $\ket{e}$. Recomputing the geometric factors of the tensorial polarizability of $\ket{e}$, we estimate a magic wavelength of $\SI{740.22\pm0.02}{\nano\metre}$~\cite{arc}, shown in Fig.~\ref{fig:SI_magic_wavelength}b.

The calculated polarizability at this wavelength is negative, leading to repulsive potentials and the atoms sitting in the nodes of the lattice. 
In order to measure the magic wavelength precisely, we block the retro-reflection of the lattice beam to obtain larger light shifts. 
We vary the beam frequency over $\SI{0.5}{\tera\hertz}$ around the predicted wavelength, and present the resulting differential light shifts as a function of the beam power in Fig.~\ref{fig:SI_magic_wavelength}a.
Fig.~\ref{fig:SI_magic_wavelength}b summarizes the data, fitted with the model function $\mathcal{A} / (\nu - \nu_0) + c$.
In this range the differential polarizability is dominated by the nearby $5\mathrm{P}_{3/2}\leftrightarrow 7\mathrm{S}_{1/2}$ line, which contributes the pole at $\nu_0$, while all other transitions are far detuned and only add the constant $c$.
The fit indeed places the pole at $\SI{741.1}{\nano\metre}$, and its zero crossing gives a magic frequency of $\SI{404.98\pm0.02}{\tera\hertz}$, corresponding to $\SI{740.26\pm0.04}{\nano\metre}$, compatible with the calculated value of $\SI{405.01}{\tera\hertz}$.

\subsection{Detailed level scheme}

\begin{figure}[t]
    \centering
    \includegraphics{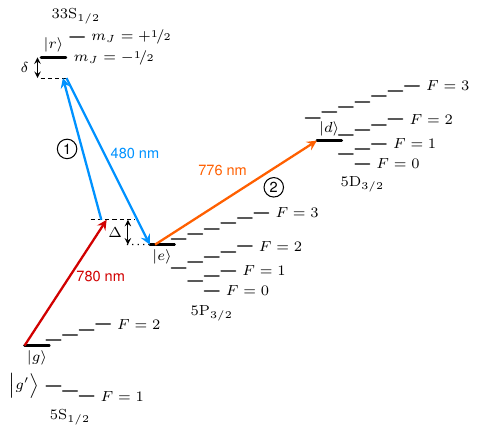}  
    \caption{
    \textbf{Extended level scheme.}
        Here we show the full level scheme for the relevant fine-structure states, with the exception of all the decay paths from state $\ket{d}$ in the $5\mathrm{D}_{3/2}$ manifold, see subsection \hyperref[sec:ExDet]{Excitation detection} for more details on this. We apply a magnetic field of about $\SI{3.3}{G}$ along the vertical direction to create an easily resolvable Zeeman splitting of the hyperfine levels.
        }
    \label{fig:SI_extended_level_scheme}
\end{figure}

In Fig.~\ref{fig:SI_extended_level_scheme} we show a more extended level scheme, with all relevant Zeeman splittings indicated, as well as the lasers involved in both the imprinting process of the subradiant state (\circled{1}) and its detection (\circled{2}).

\subsection{Heating and system degradation}

\begin{figure}[t]
    \centering
    \includegraphics{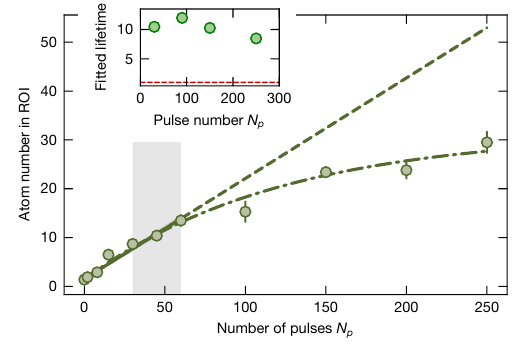}  
    \caption{
    \textbf{Heating and system degradation.}
        Number of detected excitations as a function of pulse number. A linear fit (solid line) to the first few points describes a regime where the array is not yet degraded too far and signal strength grows linearly with pulse number. Continuing the linear fit (dashed line) does not show good agreement with the rest of the data whereas a saturating function of the form $\mathcal{A} N_\mathrm{sat} \left( 1 - e^{- N_p / N_\mathrm{sat}} \right) + c$ shows good agreement with the data troughout. We always operate in the linear regime; the gray shaded area corresponds to the operating regime for Fig.~\ref{fig:2}, Fig.~\ref{fig:ramsey}, Fig.~\ref{fig:4} of the main text.
        All error bars denote the standard error of the mean (s.e.m.).
        Inset: Measured lifetime for varying number of pulses.}
    \label{fig:SI_heating}
\end{figure}

Due to the repeated probing with multiple excitation and detection pulses for each Mott insulator, we need to characterize how this degrades the array and the observable lifetime.
Fixing the detection delay to zero and varying the pulse number, we observe a saturation of the number of detected atoms with increasing pulse number.
This is attributed to heating and progressively more atoms accumulating in states that are not $\ket{g}$, thus appearing as holes to the drive.
Here, as shown in Fig.~\ref{fig:SI_heating}, we can identify a working regime where the signal strength grows linearly before eventually saturating.
We always operate in this linear regime; a reference measurement varying the pulse number shows that there is no abrupt decrease of the observed lifetime.

\subsection{Excitation detection}
\label{sec:ExDet}

To detect excitations in the $\ket{e}$ state, we employ a depumping scheme, where we couple to $\ket{d}=\ket{5\mathrm{D}_{3/2},F=2, m_F=-2}$ using a $t_d=\SI{13}{ns}$ $\pi$-pulse of the $\SI{776}{nm}$ laser.
After a decay cascade, a fraction of the initial population accumulates in the $F=1$ ground state manifold that we probe by selectively pushing out $F=2$ and imaging the remaining signal atoms.
The detection efficiency is a product of two factors: the branching ratio of the stochastic decay from $\ket{d}$ back to the ground state, and the depumping efficiency, limited by the decay of the excitation during the finite depumping pulse. 
We treat them in turn below.
All atomic data used below, branching ratios and decay rates, are taken from the \textit{Alkali Rydberg Calculator} (ARC)~\cite{arc}, and are used consistently throughout.

\subsubsection{Branching of the decay cascade}

To compute the ratio of atoms ending up in $F=1$, we calculate the decay branching ratios to create a decay matrix and, starting from $\ket{d}$, iteratively simulate four incoherent decay steps before the system fully arrives in the electronic
ground state.
For the decay chain, we consider the states
$\{5\mathrm{D}_{3/2},\allowbreak\; 6\mathrm{P}_{3/2},\allowbreak\; 6\mathrm{P}_{1/2},\allowbreak\; 6\mathrm{S}_{1/2},\allowbreak\; 4\mathrm{D}_{5/2},\allowbreak\; 4\mathrm{D}_{3/2},\allowbreak\; 5\mathrm{P}_{3/2},\allowbreak\; 5\mathrm{P}_{1/2},\allowbreak\; 5\mathrm{S}_{1/2}\}$ and the resulting final occupation distribution is
given by the following table:

\vspace{\baselineskip}
\begin{ruledtabular}
\begin{tabular}{cccccc}
 $m_F$ & -2 & -1 & 0 & 1 & 2 \\
 \hline
 $F=2$ & 36.2\% & 18.1\% & 8.2\% & 1.1\% & 0.4\% \\
 $F=1$ & --- & 24.7\% & 10.2\% & 1.1\% & --- \\
\end{tabular}
\end{ruledtabular}
\vspace{\baselineskip}

Of the initial $\ket{d}$ population, $\SI{36.2}{\percent}$ returns to $\ket{g}$ itself, $\SI{27.8}{\percent}$ ends up in the other $F=2$ sublevels, and $\SI{36.0}{\percent}$ accumulates in $F=1$, the only group which survives the push-out pulse and is imaged.

\subsubsection{Loss during the depumping pulse}

\begin{figure}[t]
    \centering
    \includegraphics{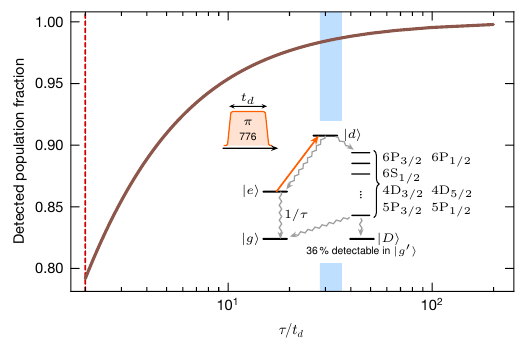}  
    \caption{
    \textbf{\SI{776}{\nano\meter} Depumping efficiency.}
    Signal is lost when the excitation decays before the depumping pulse has transferred it. The curve is obtained from a \textit{QuTiP} \cite{Johansson_qutip_2013} simulation of the four-level system drawn in the inset. An excitation of lifetime $\tau$ initialized in $\ket{e}$ is driven to $\ket{d}$ by a $\pi$-pulse of duration $t_d$, and the depumping efficiency is the transferred population normalized to that of an instantaneous pulse. It is only one factor of the detection efficiency, the other being the branching of the decay cascade into $\ket{g'}$, whose states are listed in the inset. The red dashed line indicates the natural lifetime and the blue shaded region corresponds to the fitted lifetime from Fig.~\ref{fig:2}.
    }
    \label{fig:SI_detection_efficiency}
\end{figure}

We set up a \textit{QuTiP} model~\cite{Johansson_qutip_2013} where we approximate the detection scheme with a four-level system composed of the states $\ket{g},\,\ket{e},\,\ket{d}$, and a dark state $\ket{D}$.
Here $\ket{D}$ collects every $5\mathrm{S}_{1/2}$ hyperfine sublevel other than $\ket{g}$, and is dark in the sense that the $\SI{780}{\nano\metre}$ light couples only $\ket{g}$ to $\ket{e}$.
The rates out of $\ket{d}$ are grouped by where the cascade ends: $\gamma_{d\rightarrow e}=2\pi\times\SI{41}{\kilo\hertz}$ back into $\ket{e}$, $\gamma_{d\rightarrow g}=2\pi\times\SI{258}{\kilo\hertz}$ for the cascade that ends in $\ket{g}$, and
$\gamma_{d\rightarrow D}=2\pi\times\SI{528}{\kilo\hertz}$ for everything else.
They sum to the ARC total, $\gamma_{d}=2\pi\times\SI{827}{\kilo\hertz}$.
We additionally use $\gamma_{e\rightarrow g}=2\pi\times\SI{6.07}{\mega\hertz}$.
In Fig.~\ref{fig:SI_detection_efficiency} the extracted depumping efficiency, i.e. the transferred population normalized to that of an instantaneous $\pi$-pulse, is plotted against the state lifetime $\tau$ in units of the depumping pulse duration $t_d$.
At the $t_d=\SI{13}{\nano\second}$ used throughout, this curve covers every lifetime and is independent of the three-photon Rabi rate.

\subsubsection{Delay between the two pulses}

The same four-level model reproduces the dependence of the detected signal on the delay between the $\SI{780}{\nano\metre}$ and $\SI{776}{\nano\metre}$ pulses, shown in Fig.~\ref{fig:SI_fast_pulses}c above.
For our model, we assumed the Rabi frequencies and durations of $\Omega_1=2\pi\times\SI{75}{\mega\hertz},\ \Omega_d=2\pi\times\SI{38}{\mega\hertz},\ t_p=\SI{6}{\nano\second},\ t_d=\SI{13}{\nano\second}$, close to the calibration measurements, together with the rates above.

%
%
%


\section{Numerical methods}
\label{sec:SI_numerics}

In this section, we describe in detail how we obtained the results of the numerical simulations presented in the main text.

We model the atoms as two-level systems with ground state $\ket{g} = \ket{5\mathrm{S}_{1/2}, F=2, m_F=-2}$ and excited state $\ket{e}= \ket{5\mathrm{P}_{3/2}, F=3, m_F=-3}$ with resonant frequency $\omega_0 = 2\pi c/\lambda$, where $\lambda=780~\text{nm}$, and linewidth $\Gamma_0$. 
After tracing out the free-space electromagnetic modes within the Born-Markov approximation~\cite{Lehmberg1970, Lehmberg1970b}, we describe the effective atomic dynamics with the master equation
\begin{equation}\label{eq:ME}
    \frac{\text{d}\hat{\rho}}{\text{d}t} = -\frac{\rm i}{\hbar}[\hat{H}_\text{dd} + \hat{V},\hat{\rho}] + \sum_{\bold{n},\bold{m}} \Gamma_{\bold{n}\bold{m}} \left(\hat{\sigma}^-_\bold{n} \hat{\rho}\hat{\sigma}^+_\bold{m} - \frac{1}{2}\{\hat{\sigma}^+_\bold{m}\hat{\sigma}^-_\bold{n},\hat{\rho}\}\right),
\end{equation}
where we defined the atomic excitation operators as $\hat{\sigma}^+_\bold{n} \equiv \ket{e_\bold{n}}\bra{g_\bold{n}}$.
In Equation~\eqref{eq:ME}, the total Hamiltonian of the system contains a contribution from the three photon drive $\hat{V}$, and a contribution from the dipole-dipole interactions mediated by the electromagnetic vacuum
\begin{equation}\label{eq:H_dd}
    \hH_\text{dd} = -\Delta_{3\gamma} \sum_\bold{n}  \hat{\sigma}^+_\bold{n}\hat{\sigma}^-_\bold{n} + \sum_{\bold{n}\neq\bold{m}} J_{\bold{n}\bold{m}} \hat{\sigma}^+_\bold{m} \hat{\sigma}_\bold{n},    
\end{equation}
where $\Delta_{3\gamma} \equiv \omega_L-\omega_0$ is the detuning between the two-level transition and the three photon driving.
The rates of coherent and dissipative dipole-dipole interactions are related to the free-space electromagnetic Green's function as 
\begin{equation}\label{eq:G_coupling}
    J_{\bold{n}\bold{m}} - \mathrm{i}\frac{\Gamma_{\bold{n}\bold{m}}}{2} \equiv  -\frac{3\pi \Gamma_0}{k_0} \hat{\dpp}^\dagger \boldsymbol{G}(\boldsymbol{r}_\bold{n}-\boldsymbol{r}_\bold{m},\omega_0)  \hat{\dpp},
\end{equation}
where $\dpp$ is the dipole matrix element of the atomic transition, and $\hat{\dpp} = \dpp / |\dpp|$ is the associated unit vector, and
\begin{equation}\label{eq:green}
\begin{split}
    \boldsymbol{G} (\boldsymbol{r},\omega_0) \equiv & \frac{e^{\mathrm{i} k_0 r}}{4\pi k_0^2r^3}\Big[(k_0^2r^2+\mathrm{i} k_0 r-1)\id\\
    &+(-k_0^2r^2-3 \mathrm{i} k_0r+3)\frac{\boldsymbol{r}\otimes\boldsymbol{r}}{r^2}\Big]
\end{split}
\end{equation}
is the free-space electromagnetic Green's tensor.

In the reduced two-level model of Eq.~\eqref{eq:ME}, the combined effect of the three lasers driving the three-photon transition between $\ket{g}$ and $\ket{e}$ is described by the effective driving Hamiltonian
\begin{equation}\label{eq:V_drive}
	\hat{V}\equiv \frac{\hbar\Omega_{3\gamma}}{2} \sum_\bold{n}\Big(e^{\mathrm{i} \boldsymbol{k}_{3\gamma} \cdot \boldsymbol{r}_\bold{n}}\hat{\sigma}^+_\bold{n}+ e^{-\mathrm{i} \boldsymbol{k}_{3\gamma} \cdot \boldsymbol{r}_\bold{n}}\hat{\sigma}^-_\bold{n}\Big).
\end{equation}
Equation~\eqref{eq:V_drive} is obtained after adiabatically eliminating the intermediate levels and $\Omega_{3\gamma}$ and $\boldsymbol{k}_{3\gamma}$ describe respectively the effective three-photon Rabi frequency and quasi-momentum. 

In the experiment we choose $\Omega_{3\gamma}/2\pi\approx \SI{131\pm20}{kHz}$, much weaker than the single-atom linewidth, $\Omega_{3\gamma}/\Gamma_0\approx 0.022(3)$, to avoid single-atom saturation. The drive wavevector $\boldsymbol{k}_{3\gamma} \simeq (1.09,1.09,2.49)\pi/a_{\mathrm{370}}$ targets a collective state near the corner of the Brillouin zone, whose radiative linewidth is strongly suppressed. Note that $\vert \boldsymbol{k}_{3\gamma}\vert>2\pi/\lambda$ is admissible for a three photon transition with non parallel beams. In an infinite array of pinned atoms such a mode lies outside the light cone and does not radiate at all; in a finite array the residual rate set by the boundary~\cite{Asenjo-garcia2017,zhang2020} stays well below the broadening caused by the atomic center-of-mass fluctuations. To estimate the collective linewidth $\Gamma_\text{coll}$, we diagonalize the matrix in Eq.~\eqref{eq:G_coupling} for a $20\times20$ array for 100 realization of the atomic position. For each realization, we consider the collective decay of the target state as the one of the eigenstate with largest overlap with the driving mode in Eq.~\eqref{eq:V_drive}, and, after averaging over the different realisation, we obtain $\Gamma_\text{coll}\simeq 0.032\Gamma_0$. Accordingly, for the collective mode we have $\Omega_{3\gamma}/\Gamma_\text{coll} \simeq 0.69$.

For this driving strength, saturation effects and power broadening play a major role in the dynamics of the system. To capture these effects, while still being able to simulate arrays of a size comparable to the experiment, we solve Eq.~\eqref{eq:ME} within a second-order cumulant expansion approach which retains only single- and two-body correlations of the form $\langle\hat{\sigma}_\bold{n}^\alpha\rangle $ and $\langle \hat{\sigma}^\alpha_\bold{n}\hat{\sigma}^\beta_\bold{m}\rangle$ respectively, with $\alpha,\beta=x,y,z$~\cite{Kubo1962}. The exact expression for the second-order cumulant equations for a subwavelength atomic array can be found for instance in ref.~\cite{Rubies-Bigorda2023}.

To obtain the theory results in Fig.~\ref{fig:3}, we solved for the dynamics by integrating the cumulant equations up to $t=115/\Gamma_0\simeq \SI{3}{\micro\second}$ using MATLAB ode113 solver, which implements a variable-order Adams–Bashforth–Moulton multistep method, with relative and absolute tolerances of $10^{-6}$ and $10^{-9}$. 
For the results in Fig.~\ref{fig:4}, the same equations are integrating up to $t=\SI{400}{ns}$ while driving the target mode on resonance, and the following decay is fitted with a single exponential $\mathcal{A}\exp{-t/\tau}$. 
In all simulations, the effect of atomic motion and finite filling fraction $p_F$ are included sampling over different realizations where a site is empty with probability $1-p_F$, and the atomic position is described by a normal distribution with standard deviation $\sigma = \eta \lambda/2\pi$ and $\sigma_z = \eta_z \lambda/2\pi$ along the $xy$-plane and $z$-axis respectively and where $\eta_z$ is the Lamb-Dicke parameter for the motion along the direction perpendicular to the array. 
By diagonalizing the non-Hermitian Hamiltonian, we obtain that about ten of the $\approx500$ eigenmodes carry $90\,\%$ of the drive in a perfectly filled array of the experimental size, three of them carrying half; the measured filling and atomic motion raise this number to about sixty.

In the simulations, we treat atomic motion as static disorder. This approximation is valid when the motion is slow compared with the decay rate of the driven mode~\cite{Porras2008}. Against the decay rate of the driven mode under the experimental conditions, $\Gamma_\text{coll}\approx0.07,\Gamma_0$ (filling $p_F=0.9$, $\eta=0.1$, $\eta_z=0.3$, consistent with the measured lifetime), the vertical motion remains slow, $\nu_z/\Gamma_\text{coll}\approx0.1$. The in-plane frequency is comparable to the decay rate, $\nu/\Gamma_\text{coll}\approx0.7$, so static disorder is only approximate in the plane.
This has little effect on the linewidth because the in-plane position spread is small, and in-plane motion alone still leaves a lifetime of $\simeq700\,\tau_0$ (Table~\ref{tab:budget}) more than an order of magnitude above the few tens of $\tau_0$ left by the vertical motion and the vacancies.

\subsection{Contributions to the lifetime}
\label{sec:SI_lifetime_budget}

To separate the imperfections that limit the lifetime, we simulate the experiment and analyze the result in the same way as the data.
Using the magic lattice parameters, we take a square of $20\times20$ atoms driven for $\SI{400}{\nano\second}$ with the full three-photon wavevector including its vertical component.
For each disorder realizations we sum the excitation number and fit a single exponential over the delays of Fig.~\ref{fig:2}a; the table quotes the mean and the standard deviation averaged over $100$ realizations.
For $\tau_\mathrm{lin}$ we keep the single-excitation sector and propagate the amplitudes with the non-Hermitian Hamiltonian associated to Eq.~\eqref{eq:ME}, in the limit $\Omega_{3\gamma}\rightarrow0$ where the ground state is an undepleted source.
The drive then fixes which superposition of modes is addressed, but not how strongly: $\tau_\mathrm{lin}$ is independent of the Rabi frequency, no atom saturates, and the lifetime is set by the array geometry alone.
For $\tau_\mathrm{c2}$ we integrate the second-order cumulant equations of section \hyperref[sec:SI_numerics]{Numerical methods} at the experimental Rabi frequency.
Switching the imperfections on one at a time gives the values of Table~\ref{tab:budget}.
\begin{table}[h]
    \begin{ruledtabular}
    \begin{tabular}{lrr}
    array & $\tau_\mathrm{lin}/\tau_0$ & $\tau_\mathrm{c2}/\tau_0$ \\
    \hline
    ideal finite array & $1492$ & $42.5$ \\
    in-plane motion, $\eta = 0.1$ & $743 \pm 66$ & $42.7 \pm 0.5$ \\
    vertical motion, $\eta_z = 0.3$ & $33.4 \pm 3.9$ & $24.7 \pm 1.5$ \\
    vacancies, $p_F = 0.9$ & $37.1 \pm 14.3$ & $19.7 \pm 2.9$ \\
    all three & $15.2 \pm 3.0$ & $14.0 \pm 2.1$ \\
    \end{tabular}
    \end{ruledtabular}
    \caption{Contributions to the lifetime, with the imperfections switched on one at a time. $\tau_\mathrm{lin}$ is obtained in the single-excitation sector from the non-Hermitian Hamiltonian associated to Eq.~\eqref{eq:ME}, $\tau_\mathrm{c2}$ from the
    second-order cumulant equations at the experimental drive strength.}
    \label{tab:budget}
    \vspace{0.1cm}
\end{table}
The linear column isolates what the vacancies and the motion do to the interference: vertical motion and vacancies each reduce the lifetime by more than an order of magnitude, whereas in-plane motion keeps an extended lifetime of several hundreds of $\tau_0$.
Within the cumulant expansion each excited atom acts on the rest of the array much like a vacancy, spoiling the interference that keeps the darkest modes dark~\cite{Suresh2026}, so the cleanest arrays lose the most and the spread across the table falls from a factor $\simeq 100$ to a factor $3$.
Since $\tau_\mathrm{lin}$ is the weak-drive limit of $\tau_\mathrm{c2}$, the difference between the two columns comes from the finite drive strength used in the experiment.
The combined value agrees with the measured decay of Fig.~\ref{fig:SI_fitting} and Fig.~\ref{fig:2}a.





\end{document}